\documentclass[pdflatex,sn-nature,twocolumn]{sn-jnl}

\usepackage{graphicx}%
\usepackage{multirow}%
\usepackage{amsmath,amssymb,amsfonts}%
\usepackage{amsthm}%
\usepackage{mathrsfs}%
\usepackage[title]{appendix}%
\usepackage{xcolor}%
\usepackage{textcomp}%
\usepackage{manyfoot}%
\usepackage{booktabs}%
\usepackage{algorithm}%
\usepackage{algorithmicx}%
\usepackage{algpseudocode}%
\usepackage{listings}%
\makeatletter
\let\orcidlogo\@undefined
\makeatother
\usepackage{orcidlink}

\usepackage{geometry}
\usepackage{array}
\usepackage{balance}
\let\table\tableorg
\let\endtable\endtableorg
\usepackage{float}
\usepackage[numbers,sort&compress]{natbib}
\usepackage[font=small,labelfont=bf]{caption}
\usepackage[T1]{fontenc}
\usepackage{lmodern}
\usepackage{microtype}
\usepackage{placeins}
\graphicspath{{figures/}}
\newcommand{\kpc}{\,\mathrm{kpc}}
\newcommand{\sechtwo}{\operatorname{sech}^{2}}
\newcommand{\atanh}{\operatorname{atanh}}
\newcommand{\sigsixty}{\sigma_{68}}
\makeatletter
\renewcommand{\section}{\@startsection{section}{1}{\z@}%
  {-\baselineskip}%
  {1sp}%
  {\sectionfont}}

\newcommand{\methodheading}[1]{%
  \@startsection{paragraph}{4}{\z@}%
    {-\baselineskip}%
    {1sp}%
    {\normalfont\normalsize\bfseries\raggedright}*{#1.}%
}
\renewcommand{\bmhead}{\@startsection{subparagraph}{5}{\z@}%
  {-\baselineskip}%
  {1sp}%
  {\normalfont\normalsize\bfseries\raggedright}}
\makeatother
\newcommand{\supportfigurewidth}{0.99\linewidth}
\newcommand{\figureasset}[1]{\includegraphics[width=0.99\linewidth,height=0.70\textheight,keepaspectratio]{#1}}

\begin{document}

\title{Gravitational-wave tomography of the Galactic warp with double white dwarfs}

\author*[1]{\fnm{Wen-Fan} \sur{Feng}\,\orcidlink{0000-0001-5033-6168}}\email{fengwf@pku.edu.cn}

\author[2,3]{\fnm{Yang} \sur{Huang}\,\orcidlink{0000-0003-3250-2876}}\email{huangyang@ucas.ac.cn}

\author[1,4]{\fnm{Ziming} \sur{Wang}\,\orcidlink{0000-0002-8742-8397}}\email{zwang@pku.edu.cn}

\author[1]{\fnm{Han} \sur{Wang}\,\orcidlink{0009-0007-5095-9227}}\email{han.wang.kiaa@pku.edu.cn}

\author[5]{\fnm{Ruo-Yu} \sur{Guan}\,\orcidlink{0009-0000-8680-1762}}\email{ruoyuguan.physics@gmail.com}

\author[6]{\fnm{Yong} \sur{Yuan}\,\orcidlink{0009-0002-9540-9230}}\email{yuanyong@imech.ac.cn}

\author*[5]{\fnm{Yan} \sur{Wang}\,\orcidlink{0000-0001-8990-5700}}\email{ywang12@hust.edu.cn}

\author*[1,7]{\fnm{Lijing} \sur{Shao}\,\orcidlink{0000-0002-1334-8853}}\email{lshao@pku.edu.cn}

\affil[1]{\orgdiv{Kavli Institute for Astronomy and Astrophysics},
\orgname{Peking University}, \orgaddress{\city{Beijing}, \postcode{100871}, \country{China}}}

\affil[2]{\orgdiv{School of Astronomy and Space Science}, \orgname{University of Chinese Academy of Sciences}, \orgaddress{\city{Beijing}, \postcode{100049}, \country{China}}}

\affil[3]{\orgdiv{New Cornerstone Science Laboratory}, \orgname{National Astronomical Observatories, Chinese Academy of Sciences}, \orgaddress{\city{Beijing}, \postcode{100101}, \country{China}}}

\affil[4]{\orgdiv{Department of Astronomy, School of Physics}, \orgname{Peking University}, \orgaddress{\city{Beijing}, \postcode{100871}, \country{China}}}

\affil[5]{\orgdiv{National Gravitation Laboratory, MOE Key Laboratory of Fundamental Physical Quantities Measurements, Department of Astronomy and School of Physics}, \orgname{Huazhong University of Science and Technology}, \orgaddress{\city{Wuhan}, \postcode{430074}, \country{China}}}

\affil[6]{\orgdiv{Center for Gravitational Wave Experiment, National Microgravity Laboratory}, \orgname{Institute of Mechanics, Chinese Academy of Sciences}, \orgaddress{\city{Beijing}, \postcode{100190}, \country{China}}}

\affil[7]{\orgdiv{National Astronomical Observatories}, \orgname{Chinese Academy
of Sciences}, \orgaddress{\city{Beijing}, \postcode{100101}, \country{China}}}

\abstract{Optical and infrared maps reveal the Galactic warp, but extinction and uneven coverage complicate comparisons across populations with different formation histories. Gravitational waves from double white dwarf binaries give access to obscured regions without requiring electromagnetic counterparts. Here we forecast how a future LISA--TianQin--Taiji network could reconstruct the warp, accounting for position uncertainties and source selection. In a controlled catalogue, the network recovers the prescribed warp and distinguishes its midplane bending from symmetric thickening. The warp amplitude has a relative 68\% credible half-width of 4.4\% near a Galactocentric radius of 12 kpc. At 12 kpc in a simulated Milky Way analogue, the relative half-width is 11\% with two vertical components and 25\% with one, under the same warp and flare laws. These measurements would allow comparisons of the warp traced by compact binaries, other stars and gas while constraining the flare separately.}

\maketitle

\begin{figure*}[t]
\centering
\figureasset{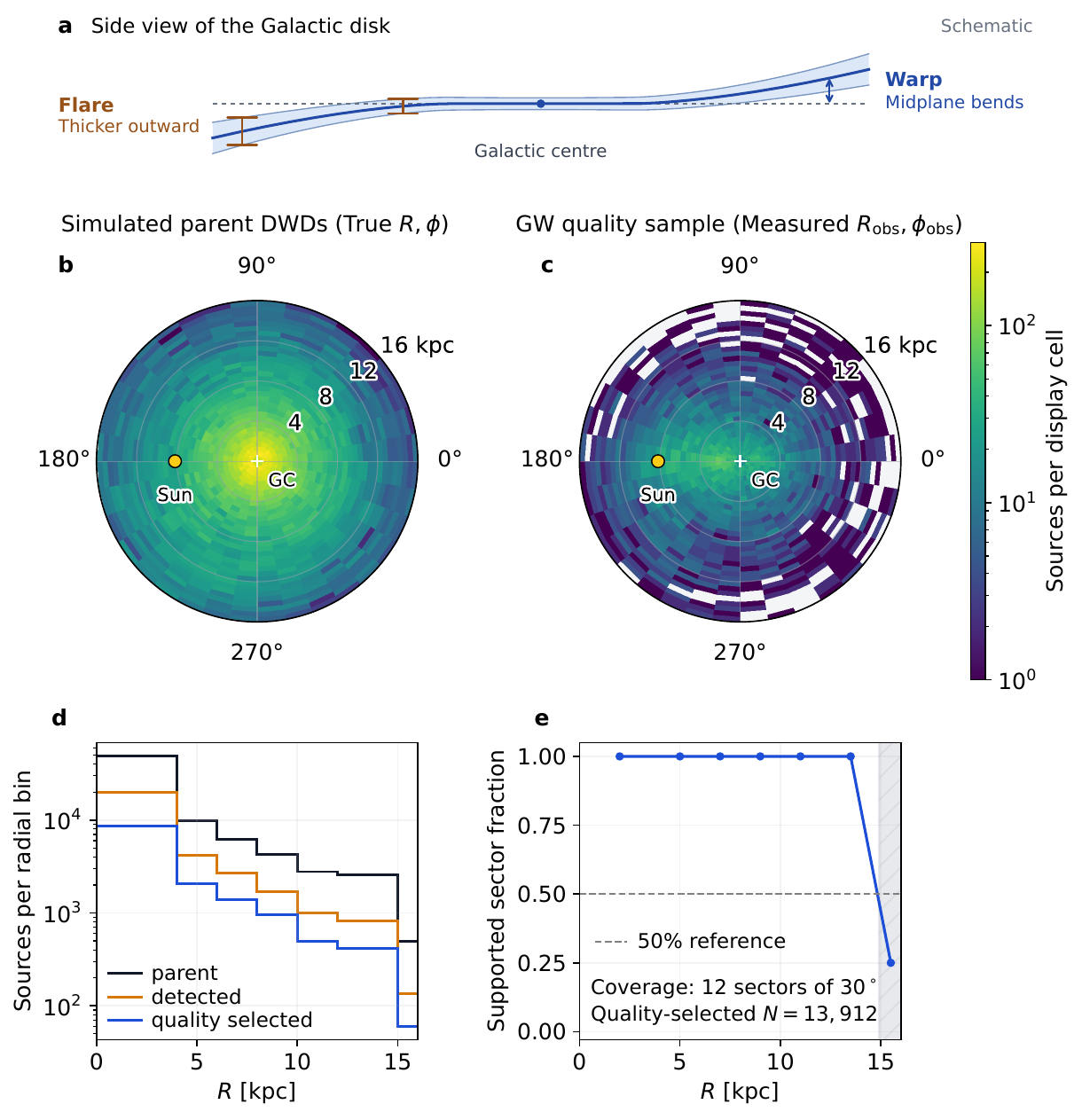}
\caption{\textbf{Galactic warp and flare geometry and spatial coverage of the controlled DWD catalogue.} \textbf{a}, Schematic cross-section through opposite azimuths at arbitrary scale. The blue midplane bends relative to the grey dashed plane. Shading and orange bars show outward thickening. \textbf{b,c}, True positions in the controlled parent catalogue and mock position measurements for its quality-selected sample, respectively. The maps use 32 radial bins of $0.5\kpc$ and 36 azimuthal bins of $10^\circ$, with a shared logarithmic count scale and colour bar. \textbf{d}, Source counts in true-radius bins $[0,4,6,8,10,12,15,16]\kpc$. \textbf{e}, Fraction of the 12 azimuthal sectors of $30^\circ$ containing at least eight quality-selected sources in each radial bin of \textbf{d}, evaluated at the true positions. The grey dashed line marks 50\% azimuthal coverage; hatching begins at the adopted radial reporting boundary, $R=14.9\kpc$. Selection and domain definitions are given in Methods.}
\label{fig:tracers}
\end{figure*}

The Milky Way's warped outer disk records how a stellar disk responds to its gravitational environment \cite{poggio2020,han2023}. The warp is a coherent displacement of the disk midplane, whereas the flare is an outward increase in its vertical thickness (Fig.~\ref{fig:tracers}a). A misaligned dark halo and perturbations from satellites can produce large-scale bending \cite{han2023,laporte2018}; warp precession provides additional dynamical information \cite{poggio2020,huang2024}. An observational question is whether populations with different formation histories share the same warp geometry.

The 21-cm line of neutral hydrogen traces the Galactic gas warp through dust \cite{levine2006}. Maps of Cepheids and near-infrared red-clump stars trace the warp in younger and older stellar populations, respectively \cite{chen2019,skowron2019,dehnen2023,cabreragadea2024,lopezcorredoira2002,uppal2024}. How differences between stellar tracers reflect age, metallicity and selection remains debated \cite{romerogomez2019,chrobakova2022,cabreragadea2024,kushwahaa2026}.

Optical and infrared stellar catalogues remain incomplete in obscured, crowded regions. A red-clump study draws on about 8.8 million stars, yet excludes an azimuthal half of the disk from its warp fit because of incompleteness and omits near-plane points from its thickness fit to avoid high extinction \cite{uppal2024}. Gravitational waves (GWs) from resolved double white dwarf (DWD) binaries could probe these regions without requiring electromagnetic counterparts, with sampling depended on GW detectability and position precision \cite{korol2017,colpi2024}. DWDs provide a tracer population shaped by star formation and binary evolution~\cite{lamberts2019,korol2022}.

Previous studies established the potential of GWs from DWDs to measure the sizes of the Galactic disk and bulge \cite{korol2019_structure}, the shape of the bar \cite{wilhelm2021}, and disk thickness through the unresolved foreground \cite{breivik2020}. The \textsc{Galena} pipeline incorporated correlated position errors into structural inference using a LISA Data Challenge catalogue \cite{zhao2026}. Previous forecasts showed that combining LISA and Taiji improves sky localization~\cite{ruan2020}. Here we forecast whether a future network combining LISA~\cite{LISA2017}, TianQin~\cite{luo2016} and Taiji~\cite{hu2017} can distinguish an azimuthally coherent warp from a symmetric flare.

We test recovery of a prescribed warp and flare in a controlled catalogue and compare warped and flat midplanes with the same flare law. To test how the vertical density affects recovery, we fit one- and two-component models to the same selected binaries from a FIRE+COSMIC Milky Way analogue~\cite{kremer2026}. The native catalogue retains the original DWD positions, and the full pre-selection population provides the reference.


The controlled catalogue provides tracers across much of the disk (Fig.~\ref{fig:tracers}). Of the 74,883 parent binaries at $0\leq R<16\kpc$, 30,197 have an expected network signal-to-noise ratio of at least 7. Of these, 13,912 pass the measurement-quality cuts for three-dimensional structural inference (Methods). The selected sample includes 2,212 binaries within $7.4\leq R<14.9\kpc$, including 585 on the side of the Galactic centre opposite the Sun, providing tracers of the far-side outer disk without requiring electromagnetic counterparts.

For the same 19,210 LISA-detectable sources, the network reduces three-dimensional position uncertainties by median factors of about 3--6 across the plotted radial bins (Extended Data Fig.~\ref{ed:quality}a). In this paired sample, the fraction satisfying all measurement-quality requirements increases from 20\% with LISA alone to 64\% with the network (Extended Data Fig.~\ref{ed:quality}f). At true $10.4\leq R<11.9\kpc$, at least eight selected sources populate 6 of the 12 azimuthal sectors with LISA alone and all 12 with the network in both catalogues. The structural fits below use the network.

Both catalogues are fitted over $0\leq R<16\kpc$. Applying the sector criterion in Fig.~\ref{fig:tracers}e to finer radial bins gives less than 50\% coverage beyond the $14.9\kpc$ bin edge in both catalogues (Methods). We report primary results at $R<14.9\kpc$ and hatch $14.9\leq R<16\kpc$ to mark its limited spatial support. The warp and thickness profiles come from global fits that share information across radii with uneven coverage.


We first test whether a prescribed warp and flare can be recovered in the presence of uncertain positions and selection effects. The controlled disk has one upward and one downward bend around each annulus, with amplitude increasing outwards. We fit the warp together with the normalization of a fixed radial flare law (Methods).

\begin{figure*}[t]
\centering
\figureasset{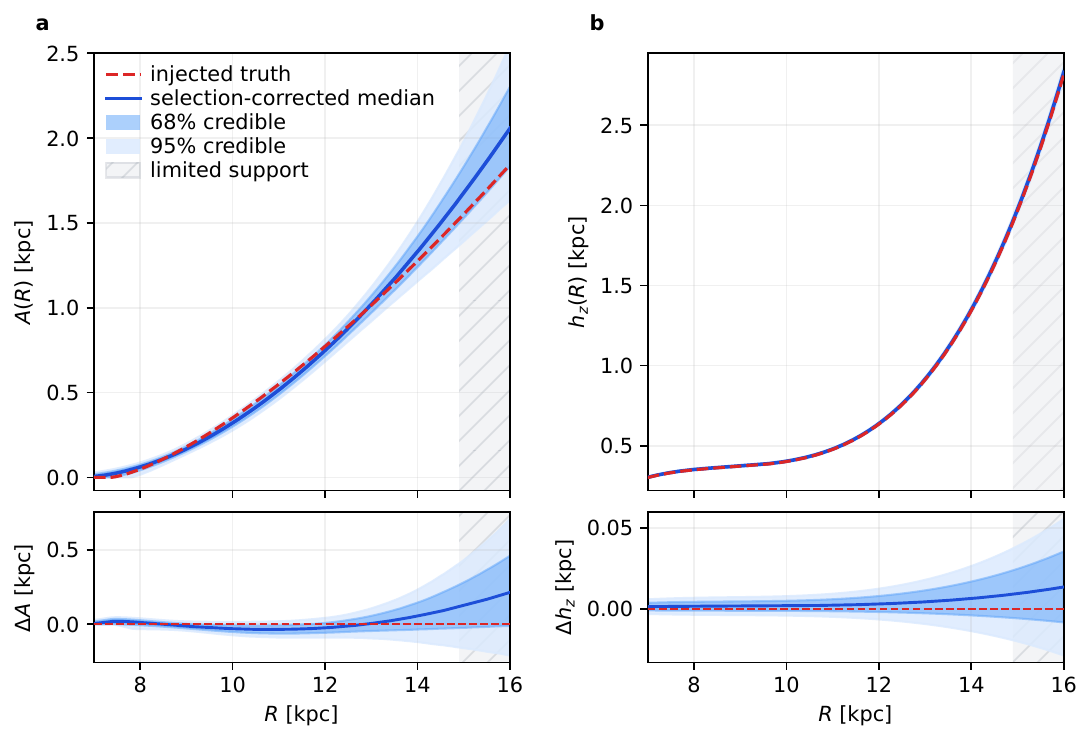}
\caption{\textbf{Recovery of a prescribed Galactic warp and flare from simulated DWD position measurements.} Blue curves show the inferred structure, with shaded 68\% and 95\% uncertainty ranges; red dashed curves show the input. Lower panels give posterior-minus-input residuals in kpc. The flare has a fixed radial form with a fitted normalization. The reconstruction uses 13,912 selected sources and one realization of measurement errors. Hatching marks the $14.9$--$16\kpc$ continuation.}
\label{fig:noisy}
\end{figure*}

The Asimov test removes random position offsets by centring each position likelihood on the injected position and retaining its forecast covariance (Extended Data Figs.~\ref{ed:asimov-parameters} and~\ref{ed:asimov-curves}). The noisy test adds one realization of the position errors (Extended Data Figs.~\ref{ed:noisy-marginals} and~\ref{ed:noisy-joint}). Both tests yield a warp consistent with the prescribed shape. Figure~\ref{fig:noisy} shows the noisy reconstruction, and Supplementary Table~\ref{tab:noisy} reports the corresponding parameter checks described in Methods.

In the noisy controlled test, the posterior median warp amplitude near $R=12\kpc$ is $0.751\kpc$, with a relative 68\% credible half-width of 4.4\% under the fixed flare shape and fitted normalization.

The warp displaces the midplane in opposite directions at different azimuths. With a common flare shape and a fitted normalization in each model, the noisy controlled catalogue favours H3 (warped) over H1 (flat) by $\ln B=303.3$, with a numerical allowance of $\Delta_{95}(\ln B)=0.8$ (Extended Data Fig.~\ref{ed:numerics}c). H3 also ranks above both constant-thickness models (Supplementary Table~\ref{tab:evidence}).


For the FIRE+COSMIC catalogue, 13,571 of the 75,702 native DWDs at $0\leq R<16\kpc$ pass the detection and measurement-quality cuts. We infer the pre-selection warp and thickness from their noisy positions, fixing the empirical in-plane distribution and normalizing for selection (Methods). The main fit uses two vertical components about a shared midplane (10D). The single-component fit (8D) uses the same warp and flare laws.

\begin{figure*}[t]
\centering
\figureasset{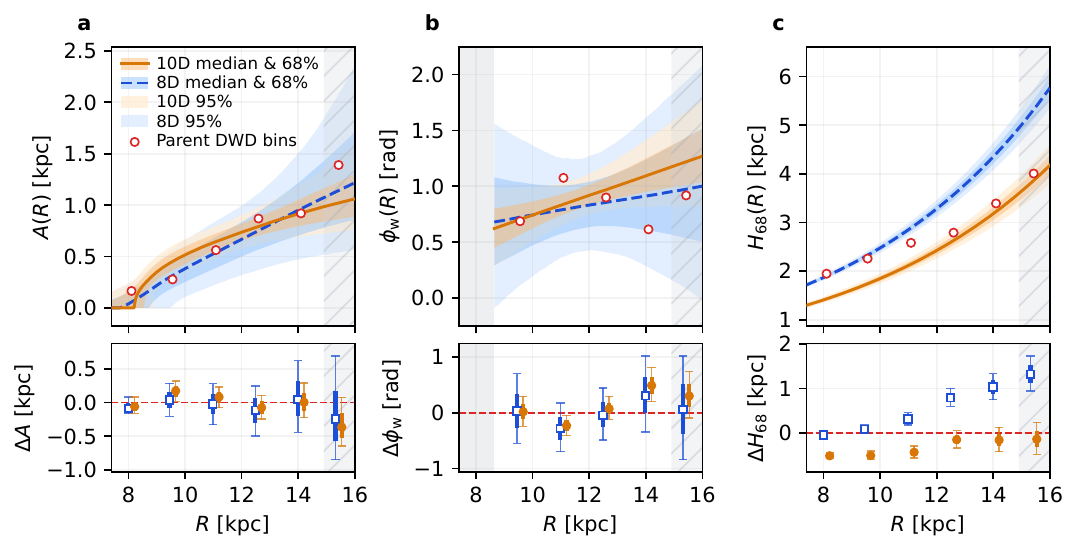}
\caption{\textbf{Warp and thickness traced by DWDs in a simulated Milky Way analogue.} Columns \textbf{a}--\textbf{c} show warp amplitude, phase and the vertical half-width $H_{68}$ enclosing 68\% of sources about the midplane. Upper panels show pointwise posterior medians and 68\% and 95\% credible bands for 10D (orange solid) and 8D (blue dashed). Red circles show the pre-selection parent measurements at each bin's median radius. Lower panels show model minus parent at matched parent $(R,\phi)$ positions in each bin. Open squares (8D) and filled circles (10D) are offset horizontally. Thick and thin bars show 68\% and 95\% credible intervals. Phase curves start where both median amplitudes reach $0.15\kpc$. Phase bands include all draws, with the local line of nodes undefined at $A(R)=0$. Binned phases also require the parent and both fitted median bin amplitudes to reach this threshold. Fits span $0\leq R<16\kpc$. Hatching marks $R\geq14.9\kpc$.}
\label{fig:native}
\end{figure*}

At $R=12\kpc$, the 10D and 8D amplitude medians are $0.736$ and $0.668\kpc$, with central 68\% credible intervals of $[0.654,0.819]$ and $[0.500,0.834]\kpc$ and relative half-widths of 11.2\% and 25.0\% (Fig.~\ref{fig:native}). The 68\% phase intervals are $[0.83,1.01]$ and $[0.63,1.04]$ rad. Median $H_{68}$ values are $2.42$ and $3.28\kpc$, with 68\% credible intervals of $[2.34,2.51]$ and $[3.19,3.37]\kpc$. The 95\% intervals on the radial twist include zero in both fits (Extended Data Fig.~\ref{ed:native-marginals}).

From 8D to 10D the amplitude median shifts by $+0.134$, $+0.068$ and $-0.037\kpc$ at 10, 12 and $14\kpc$, respectively. The six-parameter refit with the H3 profile uses the same sources, a constant phase and a fixed flare shape. At $12\kpc$ it gives $A=0.624\kpc$ with a 68\% interval of $[0.192,0.965]\kpc$ and a relative half-width of 62\% (Supplementary Fig.~\ref{supp:precision}), and $H_{68}=6.01\kpc$.

The 8D thickness medians are closer to the parent $H_{68}$ in the three bins at $7.4\leq R<11.9\kpc$. In the next two bins, up to $14.9\kpc$, 8D overestimates $H_{68}$ by $0.79$ and $1.03\kpc$ and 10D underestimates it by $0.15$ and $0.16\kpc$ (Fig.~\ref{fig:native}c). These two bins drive the reduction in the root-mean-square (RMS) of the five median thickness residuals from $0.60$ to $0.39\kpc$. Supplementary Fig.~\ref{supp:native-profiles} shows the cumulative height distributions.

For warp amplitude, the RMS of the five median residuals is $0.071\kpc$ in 8D and $0.096\kpc$ in 10D (Fig.~\ref{fig:native}a). The largest difference in absolute residuals is in $8.9\leq R<10.4\kpc$, where they are $0.038$ and $0.172\kpc$. Computing the RMS for each joint draw gives medians of $0.151$ and $0.125\kpc$ with overlapping 68\% intervals of $[0.098,0.247]$ and $[0.090,0.161]\kpc$, respectively.

The 10D broad component has a median weight of 0.410 and a median scale ratio of 5.17. For selected sources at true $12\leq R<14\kpc$, 8D and 10D predict that 55\% and 37\% lie more than $2\kpc$ from the fitted midplane, compared with 23\% from the true positions. Beyond $8\kpc$, the predictions are 4.2\% and 7.4\%, compared with 1.9\% (six of 314 selected sources).


The two-component fit narrows the native warp-amplitude interval near $12\kpc$. The credible intervals quantify precision under each vertical density. The parent-bin residuals assess recovery in one simulated analogue with one realization of position noise. The forecasts fix the in-plane distribution and detector response and use a Gaussian position likelihood and Fisher selection. Coherent vertical corrugations remain after subtracting the large-scale warp of the outer CO disk~\cite{sun2026cocorrugations}. With incomplete azimuthal coverage, unmodelled corrugations and vertical asymmetries can shift a fitted sinusoidal midplane or broaden the inferred height distribution~\cite{romerogomez2019,cabreragadea2024}.

Source confusion near 1 mHz \cite{korol2022,guan2026} could reduce the usable sample or correlate position errors, weakening outer-disk constraints. Joint analyses could account for signal overlap and subtraction residuals while using the unresolved foreground as a complementary probe of disk structure \cite{breivik2020}.

Comparing the warp and flare traced by compact binaries, other stars and gas requires common geometric definitions, overlapping radial and azimuthal coverage and a selection model for each tracer. Stars born in a warp can settle and phase mix into a vertically extended population in simulations~\cite{khachaturyants2021}, and stellar vertical motions vary with formation history~\cite{ting2019}. Connecting a measured difference to settling, heating or the origin of the warp requires individual ages, kinematics and dynamical modelling.

\section*{Methods}

\methodheading{Simulated catalogues and analysis domain}

We construct both mock catalogues from the present-day double white dwarfs with $f_{\rm GW}>1\,\mathrm{mHz}$ and $R\leq20\kpc$ in \texttt{LISA\_f3\_fiducial}~\cite{kremer2026,kremer2026data}. This catalogue combines \texttt{COSMIC} binaries with the metallicity-dependent star formation history and stellar positions of the FIRE-2 Milky Way analogue $m12i$~\cite{thiele2023}. The native catalogue retains the supplied positions. In the supplied Galactocentric frame, $R=(X^2+Y^2)^{1/2}$ and $\phi=\operatorname{atan2}(Y,X)$ modulo $2\pi$. We place the observer at $(-R_0,0,0.025\kpc)$, where $R_0=8.178\kpc$ is the adopted solar Galactocentric radius~\cite{gravity2019}. We express heliocentric directions in J2000 ecliptic coordinates. We draw $\cos\iota$, $\psi$ and $\Phi_{\rm c}$ uniformly on $[-1,1]$, $[0,\pi)$ and $[0,2\pi)$, respectively.

For the controlled catalogue, we retain sources with $|Z_{\rm original}|\leq10\kpc$ and replace $Z$ at fixed $R$, $\phi$ and intrinsic binary properties. We estimate the original midplane by the median height in radial bins and 12 equal azimuthal sectors. We rank residuals in radial--age bins, assigning quantile $(k-\tfrac12)/n$ to rank $k$ among $n$ sources. Both steps use the radial bin and then the full controlled input as fallbacks for groups with fewer than 50 sources. We permute quantiles within each effective group (seed 20260630), clip them to $[10^{-6},1-10^{-6}]$ and map the resulting quantile $u$ to
\begin{equation}
Z_{\rm control}=Z_{\rm w}(R,\phi)+h_z(R)\atanh(2u-1)\,.
\label{eq:controlled-generation}
\end{equation}
The radial edges are $[0,4,6,7.4,9,11,13,15,17.5,20]\kpc$ and the age edges are $[0,4,8,15]\,\mathrm{Gyr}$. Simulation ages enter only this construction.

The likelihood, parent distribution and selection normalization use the latent domain $0\leq R<16\kpc$. We report primary results at $R<14.9\kpc$. In both catalogues, the fraction of 12 equal sectors in true azimuth with at least eight quality-selected sources falls from $6/12$ in $13.4\leq R<14.9\kpc$ to $5/12$ in $14.9\leq R<16\kpc$. Figure~\ref{fig:tracers}e shows the controlled coverage in coarser radial bins.

\methodheading{Network measurements and quality selection}

We assume continuous observations for $T_{\rm obs}=4$ yr per detector for LISA, TianQin and Taiji. We use the \texttt{GWSpace} package~\cite{li2025gwspace} to compute the time-dependent detector responses and instrumental noise spectra in the $A$, $E$ and $T$ time-delay interferometry channels. Signal power and data Fisher matrices are averaged analytically over carrier phase. We treat binaries independently and omit signal overlap, the unresolved foreground and subtraction residuals. The waveform parameters are
\begin{equation}
\boldsymbol{\eta}=(\ln\mathcal A,\cos\iota,\psi,
\theta_{\rm ecl},\varphi_{\rm ecl},f,\dot f,\Phi_{\rm c})\,,
\label{eq:measurement-parameters}
\end{equation}
where $\mathcal A$ is the intrinsic strain amplitude, $\iota$ the inclination, $\psi$ the polarization angle and $\Phi_{\rm c}$ the initial carrier phase. Ecliptic colatitude $\theta_{\rm ecl}$ and longitude $\varphi_{\rm ecl}$ are in radians. The GW frequency is $f$, with derivative $\dot f$.

For circular binaries with positive, GW-driven chirps, the chirp mass $\mathcal M_{\rm GW}$ and distance $D$ follow from
\begin{equation}
\begin{aligned}
\dot f &= \frac{96}{5}\pi^{8/3}
  \left(\frac{G\mathcal M_{\rm GW}}{c^3}\right)^{5/3}f^{11/3}\,,\\
D &= \frac{5c}{48\pi^2}\frac{\dot f}{\mathcal A f^3}\,.
\end{aligned}
\label{eq:chirp-distance}
\end{equation}
The forecast omits chirp contributions from tides and mass transfer~\cite{toubiana2024} and line-of-sight Galactic acceleration~\cite{ebadi2025}. We propagate the inverse data Fisher matrix to $\boldsymbol q=(\ln D,\theta_{\rm ecl},\varphi_{\rm ecl})$ using
\begin{equation}
C_q=J_{q\eta}\Gamma_{\rm data}^{-1}J_{q\eta}^{\mathsf T}\,,
\qquad
J_{q\eta}=\frac{\partial\boldsymbol q}{\partial\boldsymbol\eta}\,.
\label{eq:measurement-covariance}
\end{equation}
The covariance uses data curvature alone. We also propagate $C_q$ to Galactocentric coordinates for Extended Data Fig.~\ref{ed:quality}.

The deterministic selection indicator $S_{\rm F}(\boldsymbol u)$ requires $\rho_{\rm Network}\geq7$ for detection and $|\dot f|/\sigma_{\dot f}>3$ and $\sigma_D/D\simeq\sqrt{(C_q)_{11}}<0.3$ for a useful distance estimate. We use dimensionless frequency coordinates $fT_{\rm obs}$ and $\dot f T_{\rm obs}^{2}$ for the Fisher eigenvalue cut. We reject sources if the smallest scaled eigenvalue is below $10^{-12}$ times the largest or if halving a finite-difference step changes a waveform derivative by more than $20\%$ of the finer-step derivative's norm. We evaluate the indicator at the simulated positions and binary parameters $\boldsymbol u$ of the mocks and selection injections. Within the latent domain, 13,912 controlled and 13,571 native sources pass. Figure~\ref{fig:tracers}c shows 13,844 selected controlled sources in its measured-radius plotting range.

For a distance-only sensitivity check, we rescale the expected SNR and Fisher errors under Gaussian perturbations of $\ln D$ with variance $(C_{q,i})_{11}$, holding the sky position and other source parameters fixed. Reapplying the cuts gives expected failure fractions of 7.9\% for the controlled catalogue and 8.0\% for the native catalogue among the originally selected sources.

\methodheading{Vertical density and controlled models}

H0--H3 pair flat (H0, H1) or warped (H2, H3) midplanes with constant thickness (H0, H2) or a prescribed flare shape (H1, H3). All four models use a single $\sechtwo$ density~\cite{spitzer1942} about the local midplane $Z_{\rm w}$, with scale $h_z(R)$ and structural parameters $\boldsymbol{\Theta}$,
\begin{equation}
p(Z\mid R,\phi,\boldsymbol{\Theta})=
\frac{1}{2h_z(R)}
\sechtwo\!\left[\frac{Z-Z_{\rm w}(R,\phi)}{h_z(R)}\right] \,.
\label{eq:vertical}
\end{equation}
The $m=1$ warp bends the midplane $Z_{\rm w}$ equally above and below $z_0$ around each warped annulus. The flare broadens the symmetric distribution about this midplane with radius~\cite{han2023}. Counts above and below global $Z=0$ depend on the warp and selection.

The controlled warp-and-flare model (H3) has parameters
\begin{equation}
\boldsymbol{\Theta}_{\rm control}
=\left(z_0,\ln(h_{\rm ref}/\mathrm{kpc}),
A_{20},\beta,R_{\rm w},\phi_{\rm w}\right) \,.
\label{eq:controlled-parameters}
\end{equation}
We adapt the sinusoidal power-law warp of Uppal et al.~\cite{uppal2024},
\begin{equation}
\begin{split}
Z_{\rm w}(R,\phi)&=z_0+A_{20}
\left[\frac{\max(R-R_{\rm w},0)}{20\kpc-R_{\rm w}}\right]^\beta\\
&\qquad\times\sin(\phi-\phi_{\rm w}) \,.
\end{split}
\label{eq:controlled-warp}
\end{equation}
The amplitude normalization $A_{20}$ is defined at 20 kpc, beyond the fitted domain. In flared models we set $h_z(R)=h_{\rm ref}\,g(R)/g(8.34\kpc)$, where $h_{\rm ref}=h_z(8.34\kpc)$. We use the radial template from equation~(13) and Table~3 of Uppal et al.~\cite{uppal2024}, with $x=(R-8.34\kpc)/\mathrm{kpc}$ and clipping across the analysis domain,
\begin{equation}
\begin{split}
g(R)&=\operatorname{clip}\!\Bigl[0.358\bigl(1+0.060x\\
&\qquad-0.021x^2+0.017x^3\bigr),\,0.08,\,3.0\Bigr]~\kpc \,.
\end{split}
\end{equation}
The lower clip keeps the extrapolated template positive at $R\lesssim5.42\kpc$. The upper clip is reached beyond the fitted domain. The template supplies the radial shape of our $\sechtwo$ scale. Uppal et al. fitted an exponential vertical profile. 

The constant-thickness models set $h_z=h_{\rm ref}$. Pairwise comparisons at a common flare or midplane shape isolate the effect of changing the other. We use matched priors on shared parameters, uniform on $z_0\in[-1,1]\kpc$, $A_{20}\in[0,8]\kpc$, $\beta\in[0.2,3.5]$, $R_{\rm w}\in[4,12]\kpc$ and $\phi_{\rm w}\in[-\pi,\pi]$, and log-uniform on $h_{\rm ref}\in[0.03,5]\kpc$. Supplementary Table~\ref{tab:noisy} gives the controlled injections.

\methodheading{Native model and reference fits}

We model DWD heights with one or two $\sechtwo$ components. Ma et al.~\cite{ma2017firevertical} fitted two such components to the stellar density near $R=8\kpc$ in an earlier FIRE simulation of $m12i$. Yu et al.~\cite{yu2021firethickdisc} found $\sechtwo$ profiles for kinematically separated stellar discs in most of their FIRE-2 galaxies. The DWD fits have parameter vectors
\begin{equation}
\begin{aligned}
\boldsymbol{\Theta}_{8}&=(z_0,A_0,R_{\rm w},\beta,\phi_0,k_\phi,h_0,R_f)\,,\\
\boldsymbol{\Theta}_{10}&=(z_0,A_0,R_{\rm w},\beta,\phi_0,k_\phi,h_0,R_f,\epsilon,\kappa)\,.
\end{aligned}
\end{equation}
Both fits use $Z_{\rm w}=z_0+A(R)\sin[\phi-\phi_{\rm w}(R)]$. Where $A>0$, $\phi_{\rm w}$ is the line-of-nodes azimuth relative to $Z=z_0$, and $k_\phi$ is its radial gradient at the simulated epoch.  A linear phase permits a radial twist, and an exponential scale describes radial thickening with one length. With $R_0$ as the reference radius, the radial profiles are
\begin{align}
A(R)&=A_0[\max(R-R_{\rm w},0)/R_0]^\beta \,,\\
\phi_{\rm w}(R)&=\phi_0+k_\phi(R-R_0) \,,\\
h_z(R)&=h_0\exp[(R-R_0)/R_f] \,.
\end{align}
Here $A_0=A(R_{\rm w}+R_0)$, $\phi_0=\phi_{\rm w}(R_0)$ and $h_0=h_z(R_0)$. We use the controlled prior bounds for $z_0,R_{\rm w},\beta,\phi_0$ and a uniform prior on $A_0\in[0,8]\kpc$ in both native fits. The prior on $k_\phi$ is uniform on $[-20,20]$ degrees per kpc. The priors on $h_0\in[0.03,5]\kpc$ and $R_f\in[1,40]\kpc$ are log-uniform.

With $\Delta Z=Z-Z_{\rm w}$ and $h=h_z(R)$, write the density in equation~(\ref{eq:vertical}) as $f_h(\Delta Z)=\sechtwo(\Delta Z/h)/(2h)$. The native vertical densities are
\[
\begin{aligned}
p_{8}(\Delta Z\mid R)&=f_h(\Delta Z)\,,\\
p_{10}(\Delta Z\mid R)&=(1-\epsilon)f_h(\Delta Z)+\epsilon f_{\kappa h}(\Delta Z)\,.
\end{aligned}
\]
The 10D mixture describes a narrow core and extended wings about one midplane. Both scales grow with radial e-folding length $R_f$. The priors are uniform on the broad weight $\epsilon\in[0.001,0.95]$ and log-uniform on the scale ratio $\kappa\in[1.01,20]$. At $R_0$, $h_0$ is the sole scale in 8D and the narrow scale in 10D. The event and selection integrals use the fitted density. The 6D M3 refit has constant phase and a fixed flare shape. In all three fits, $H_{68}(R)$ solves $P(|Z-Z_{\rm w}|\leq H_{68}\mid R,\phi,\boldsymbol{\Theta})=0.68$.

To assess recovery against the full simulated population, we use radial bins with edges $[7.4,8.9,10.4,11.9,13.4,14.9,16]\kpc$ and at least 50 sources per bin. In each bin, we fit $m(\phi)=c_0+c_s\sin\phi+c_c\cos\phi$ to the parent heights by least squares. The amplitude is $(c_s^2+c_c^2)^{1/2}$, and $H_{68}$ is the 68th percentile of $|Z-m(\phi)|$ (Fig.~\ref{fig:native}). For each model parameter vector $\Theta$, we fit the same harmonic $m_{\Theta,b}$ to the model midplane at the parent positions in bin $b$. The mean of $P_\Theta(|Z-m_{\Theta,b}(\phi_j)|\leq h\mid R_j,\phi_j)$ over those positions gives $F_b(h\mid\Theta)$, with $H_{68,b}$ defined by $F_b(H_{68,b}\mid\Theta)=0.68$.

We derive bin phase from $\operatorname{atan2}(-c_c,c_s)$ and unwrap the model-minus-parent phase differences about their posterior circular mean over draws with nonzero bin amplitude. The RMS for $X=A$ or $H_{68}$ is $[\sum_{b=1}^{5}(X_b-X_{b,\mathrm{par}})^2/5]^{1/2}$ over the five bins below $14.9\kpc$. We compute it from the binwise posterior medians and separately for each joint draw. For thickness, 11.7\% of the 8D posterior weight and 96.7\% of the 10D weight give an RMS at most $0.50\kpc$.

For 8D and 10D, we fit all parameters jointly at the exact simulated positions. The full-parent projection maximizes $\sum_{j=1}^{75\,702}\ln p(Z_j\mid R_j,\phi_j,\boldsymbol\Theta)$. The selected-source reference provides a baseline for the noisy GW fit at fixed catalogue membership (Extended Data Fig.~\ref{ed:native-marginals}). It restricts the sum to the 13,571 selected binaries and adds the selection-normalization term in equation~(\ref{eq:likelihood}). Both fits target the pre-selection population. The 10D references give $A(12\kpc)=0.617$ and $0.682\kpc$, respectively. In 10D, ten of 11 full-parent starts and four of eight selected-source starts recover log likelihoods within 0.2 nat of their respective best values. The 8D selected-source mode gives $h_0=2.270\kpc$ and $R_f=7.593\kpc$, with GW posterior medians of $2.31$ and $7.09\kpc$.

Refitting the bin midplane at each selection stage gives successively smaller $H_{68}$ in all six bins. In $11.9\leq R<13.4\kpc$, the parent, signal-to-noise-selected and quality-selected half-widths are $2.79$, $1.81$ and $1.53\kpc$. For the tail diagnostic, we compare selection-weighted predictions with empirical fractions from the true selected positions in bins of true radius. For each of 32 posterior draws per model, both fractions use the draw's warped midplane. We report the median fractions.

\methodheading{Coordinate-marginalized likelihood}

Galactic height depends on both distance and sky direction, so we integrate over each source's latent position $\boldsymbol{x}_i=(R_i,\phi_i,Z_i)$. The position data $d_i$ give a Gaussian likelihood in $\boldsymbol q$ centred on $\widehat{\boldsymbol q}_i$, with the full Fisher covariance $C_{q,i}$ held fixed (equation~(\ref{eq:measurement-covariance})). In the noisy catalogues, each centre is one draw from $\mathcal{N}(\boldsymbol q_{i,\mathrm{true}},C_{q,i})$, where $\boldsymbol q_{i,\mathrm{true}}$ is the simulated position in $\boldsymbol q$ coordinates. The controlled Asimov test sets $\widehat{\boldsymbol q}_i=\boldsymbol q_{i,\mathrm{true}}$ with the same covariance~\cite{cowan2011}.

We fix each event's frequency and chirp mass at their forecast values. The position density $p(\boldsymbol{x}_i\mid\boldsymbol{\Theta})$ is the product of the empirical in-plane density $p_0$ (equation~(\ref{eq:empirical-inplane})) and the fitted single- or two-component vertical density. Conditional on the selected count $N$, we use
\begin{equation}
\begin{split}
\ln\mathcal{L}(\boldsymbol{\Theta})
&=\sum_{i=1}^{N}\ln\!\int p(d_i\mid\boldsymbol{x}_i)\, p(\boldsymbol{x}_i\mid\boldsymbol{\Theta})\,\mathrm{d}\boldsymbol{x}_i\\
&\quad-N\ln\alpha(\boldsymbol{\Theta})+\mathrm{constant}\,.
\end{split}
\label{eq:likelihood}
\end{equation}
Here $\alpha(\boldsymbol{\Theta})$ is the expected fraction of the parent population passing the selection cuts (equation~(\ref{eq:selection-integral})). For cuts on full detector data $y$, $S_{\rm obs}(y_i)=1$ factors out for retained events, and $p_{\rm det}(\boldsymbol u)=\int S_{\rm obs}(y)p(y\mid\boldsymbol u)\,\mathrm{d}y$ gives the inclusion probability~\cite{mandel2019selection} at $\boldsymbol u$. For the position summary $d_i$, the joint density with inclusion $I_i=1$ is $p(d_i\mid\boldsymbol u)P(I_i=1\mid d_i,\boldsymbol u)$. The inclusion factor~\cite{essick2024selection} accounts for shared noise and factors out when independent of $\boldsymbol u$ at fixed $d_i$. In the deterministic mock this factor is $S_{\rm F}(\boldsymbol u)$, equal to unity at the true parameters of each retained source. For the Gaussian position likelihoods used here, equation~(\ref{eq:likelihood}) approximates the event integral by dropping this factor and uses $S_{\rm F}$ in $\alpha$.

The in-plane density $p_0$ is per $\mathrm{d}R\,\mathrm{d}\phi$. The physical volume elements in Galactocentric and ecliptic coordinates give the Jacobian
\begin{equation}
\left|\frac{\partial(R,\phi,Z)}
{\partial(\ln D,\theta_{\rm ecl},\varphi_{\rm ecl})}\right|
=\frac{D^3\sin\theta_{\rm ecl}}{R}\,.
\label{eq:coordinate-jacobian}
\end{equation}
We estimate $p_0(R,\phi\mid f,\mathcal M_{\rm GW})$ from each pre-selection parent catalogue over the latent domain. Crossing four parent quantile bins in $\ln f$ with three in $\ln\mathcal M_{\rm GW}$ gives 12 groups. Within each group we use radial edges $[0,4,6,7.4,9,11,13,15,16]\kpc$ and 24 equal azimuthal bins on $[0,2\pi)$. The density in group $g$ and cell $c$ is
\begin{equation}
\begin{split}
p_{0,gc}&=\frac{n_{gc}+\tau P_c}
{(n_g+\tau)\,\Delta R_c\,\Delta\phi_c}\,,\\
P_c&=\frac{n_{\cdot c}+1/2}{J+C/2}\,,\qquad \tau=200\,.
\end{split}
\label{eq:empirical-inplane}
\end{equation}
Here $n_{gc}$ counts parents in group $g$ and cell $c$, $n_g=\sum_c n_{gc}$ and $n_{\cdot c}=\sum_g n_{gc}$. $J$ counts all parents and $C=8\times24$ all cells. The pooled probabilities $P_c$ regularize sparse cells within each frequency--chirp-mass group. The quantities $\Delta R_c,\Delta\phi_c$ are the cell widths. We wrap $\phi$ periodically and set $p_0=0$ outside the latent domain.

On fixed, independently scrambled Sobol nodes transformed from Gaussian to Galactocentric coordinates, we average the vertical density with weights proportional to $p_0$ times the Jacobian (Supplementary Table~\ref{tab:production}). Per-event weight normalization adds a constant to $\ln\mathcal L$.

\methodheading{Selection normalization}

Warp and flare change the distribution of heliocentric distances and directions at fixed $(R,\phi)$, so the expected fraction passing the cuts depends on $\boldsymbol\Theta$. The pre-selection parent catalogue defines the reference population. In the event integrals, the smoothed $p_0$ approximates the catalogue’s in-plane distribution at fixed frequency and chirp mass. For the selection average, we keep each parent's original $(R_j,\phi_j)$ paired with its frequency and mass properties $\boldsymbol\lambda_j$ and average $S_{\rm F}$ over $Z$ and orientation $\boldsymbol\omega=(\cos\iota,\psi)$, with isotropic density $\pi(\boldsymbol\omega)=1/(2\pi)$ on $[-1,1]\times[0,\pi)$,
\begin{equation}
\begin{split}
\alpha(\boldsymbol\Theta)
&=\frac{1}{J}\sum_{j=1}^{J}\int
p(Z\mid R_j,\phi_j,\boldsymbol\Theta)\\
&\quad\times S_{\rm F}(R_j,\phi_j,Z,\boldsymbol\lambda_j,\boldsymbol\omega)
\,\pi(\boldsymbol\omega)\,\mathrm{d}Z\,\mathrm{d}\boldsymbol\omega\,.
\end{split}
\label{eq:selection-integral}
\end{equation}
Each parent uses $L=24$ independent digital shifts of a Sobol net with $K=128$ nodes (3,072 per parent). We draw orientations from $\pi$ and heights from the fixed proposal
\begin{equation}
q_Z(Z\mid R,\phi)=\frac{1}{64}\sum_{\ell=1}^{64}
\frac{\sechtwo[(Z-\mu_\ell)/h_\ell]}{2h_\ell}\,.
\label{eq:selection-proposal}
\end{equation}
The component midplanes $\mu_\ell(R,\phi)$ and scales $h_\ell(R)$ come from 56 quasi-random prior anchors and eight defensive anchors, including a $20\kpc$ scale component. The mixture has support on all $Z$. The two catalogues use separate mixtures, and the six- and ten-parameter native refits reuse the native proposal.

At node $(j,r,k)$, we store $S_{jrk}=S_{\rm F}(R_j,\phi_j,Z_{jrk},\boldsymbol\lambda_j,\boldsymbol\omega_{jrk})$ and use the importance weight
\begin{equation}
w_{jrk}(\boldsymbol\Theta)=
\frac{p(Z_{jrk}\mid R_j,\phi_j,\boldsymbol\Theta)}
{q_Z(Z_{jrk}\mid R_j,\phi_j)}\,.
\label{eq:selection-weight}
\end{equation}
We estimate $\alpha$ with a control variate from the other shifts of the same parent,
\begin{align}
c_{jr}(\boldsymbol\Theta)
&=\frac{\sum_{r'\ne r}\sum_k S_{jr'k}w_{jr'k}}
{\sum_{r'\ne r}\sum_k w_{jr'k}}\,,\label{eq:selection-control}\\
\widehat\alpha(\boldsymbol\Theta)
&=\frac{1}{JLK}\sum_{j,r,k}
\left[c_{jr}+(S_{jrk}-c_{jr})w_{jrk}\right]\,.
\label{eq:selection-estimator}
\end{align}
The control is independent of the held-out shift. Since $\mathbb{E}_{q_Z}[w_{jrk}]=1$, the correction term $c_{jr}(1-w_{jrk})$ has zero expectation. With identical stored indicators, a parent contributes their common value. We update weights and controls on fixed nodes, proposal densities and indicators.

\methodheading{Posterior inference and numerical validation}

We use \texttt{dynesty}~\cite{speagle2020} for posterior sampling (Supplementary Table~\ref{tab:production}) and controlled-model evidence estimates (Supplementary Table~\ref{tab:evidence}). Posterior weights yield joint credible regions and pointwise profile intervals. Controlled parameter offsets use the central 68\% half-width $\sigsixty$. For the radial amplitude we report $\sigma_{68}[A(R)]=(Q_{84}-Q_{16})/2$ and its ratio to $Q_{50}$. In both controlled tests, all six injected values lie within their marginal 95\% intervals. The signed median offsets are reported in units of $\sigsixty$ (Extended Data Fig.~\ref{ed:asimov-parameters} and Supplementary Table~\ref{tab:noisy}).

Near $12\kpc$, the controlled amplitude has a 68\% interval of $[0.718,0.785]\kpc$ and the vertical scale is $0.640\kpc$ with a 68\% interval of $[0.635,0.645]\kpc$. Near $14\kpc$, the relative amplitude half-width for the controlled fit is 6.8\%. At $14\kpc$, the ten-, eight- and six-parameter native fits give 14.0\%, 26.9\% and 54.3\%, respectively (Supplementary Fig.~\ref{supp:precision}).

At 64 support points of the 10D GW posterior, we compare numerical settings after subtracting the weighted mean of the log-likelihood shifts. Refining the full event integral from 1,024 to 8,192 nodes per source gives a maximum relative change of 0.103 nat (limit 0.20 nat). Changing selection-node count and response-time resolution gives maximum centred shifts of 0.067 and 0.225 nat (limits 0.20 and 0.25 nat). The largest 95\% half-width from digital shifts is 0.098 nat (limit 0.23 nat). These selection checks are shown in Extended Data Fig.~\ref{ed:numerics}b.

We report log Bayes factors for H0--H3 on the same noisy controlled catalogue, relative to H3/M3 and with matched priors on shared parameters. Numerical tests use nested subsets of 1,536 selection nodes, a 2,048-point response grid in place of 4,096 points, and variation across randomized shifts (Extended Data Fig.~\ref{ed:numerics}). The conservative allowance $\Delta_{95}$ adds the 95\% half-widths from randomized integration and pilot nested sampling to the absolute shifts from node count, time resolution and support quadrature. Each controlled ranking satisfies $|\widehat{\ln B}|-\Delta_{95}>5$ (Supplementary Table~\ref{tab:evidence}).

\methodheading{Use of AI-assisted tools}

W.-F.F. conceived the scientific questions and study design, used OpenAI GPT-6.1 Sol under the author’s supervision to assist in developing and debugging analysis and plotting code and drafting the manuscript, validated all results through the checks described in Methods, interpreted the results and takes full responsibility for the work.

\backmatter

\bmhead{Data availability}
The upstream double-white-dwarf catalogue \texttt{LISA\_f3\_fiducial.tar.gz} (version 1) is available on Zenodo~\cite{kremer2026,kremer2026data} at \url{https://doi.org/10.5281/zenodo.19615369}. The mock catalogues and numerical source data for the figures and tables are available at \url{https://github.com/wenfanfeng/gw-warp/releases/tag/v0.31.1}.

\bmhead{Code availability}
The analysis and plotting code is available at \url{https://github.com/wenfanfeng/gw-warp/tree/v0.31.1}.

\bmhead{Acknowledgements}
We thank Jiang-Chuan Yu, Yan Sun, Tan Liu, and Feihong He for helpful discussions.
This work was supported by the China Postdoctoral Science Foundation under Grant No. 2025M783222, the National Natural Science Foundation of China (12605086, 12573042, 12447109, 12673046), the Beijing Natural Science Foundation (1242018), the National SKA Program of China (2020SKA0120300), the Max Planck Partner Group Program funded by the Max Planck Society, the National Key Research and Development Program of China (Nos.~2022YFC2205201 and 2023YFC2206702), the High-performance Computing Platform of Peking University, and the High-performance Computing Platform of Huazhong University of Science and Technology.

\bmhead{Author contributions}
W.-F.F.: research design, methodology development, code validation, results interpretation, manuscript drafting and project coordination. 
Y.H.: review of the warp and flare models and of the interpretation of the fits.
Z.W.: verification of the selection-effect calculations and proposal for the six-parameter refit of the native catalogue.
H.W.: verification of calculations using \texttt{GWSpace}.
R.-Y.G.: execution of six- and ten-parameter fits to the native catalogue on the High-performance Computing Platform of Huazhong University of Science and Technology.
Y.Y.: review of the Bayesian parameter inference.
Y.W.: proposal for a ten-parameter fit to the native catalogue and coordination of the computing resources.
L.S.: review of the Asimov test and project coordination.
All authors discussed the results, provided feedback on the analysis and manuscript, and reviewed and approved the final version.

\bmhead{Competing interests}
The authors declare no competing interests.


\bibliography{sn-bibliography}


\clearpage
\onecolumn

\section*{Extended Data}
\setcounter{figure}{0}
\renewcommand{\theHfigure}{ed.\arabic{figure}}
\captionsetup[figure]{name=Extended Data Fig.}
\setlength{\intextsep}{4pt}
\renewcommand{\figureasset}[1]{\includegraphics[width=\supportfigurewidth,keepaspectratio]{#1}}

\begin{figure}[H]
\renewcommand{\supportfigurewidth}{0.99\linewidth}
\centering
\figureasset{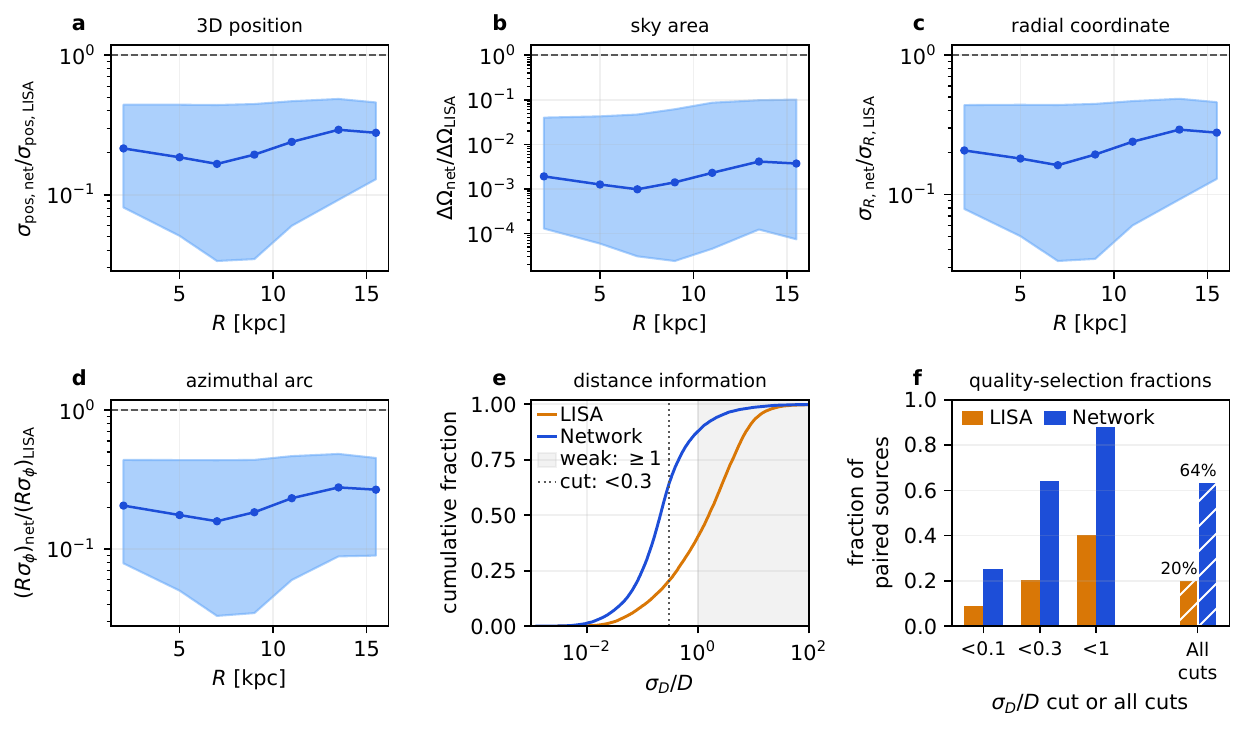}
\caption{\textbf{DWD position information and measurement-quality selection with LISA and the LISA--TianQin--Taiji network.} All panels compare the same 19,210 LISA-detected DWDs before quality cuts. \textbf{a--d}, Median network-to-LISA uncertainty ratios and central 68\% scatter across sources. \textbf{e}, Cumulative distance-uncertainty distributions. The dotted line marks the cut $\sigma_D/D<0.3$, and grey shading denotes $\sigma_D/D\geq1$. \textbf{f}, Fractions passing three distance-only cuts and all measurement-quality requirements (hatched bars). The full cuts use each configuration's Fisher uncertainties and numerical diagnostics (Methods). The full-cut fractions are 20\% for LISA and 64\% for the network.}
\label{ed:quality}
\end{figure}

\clearpage

\begin{figure}[H]
\renewcommand{\supportfigurewidth}{0.64\linewidth}
\centering
\figureasset{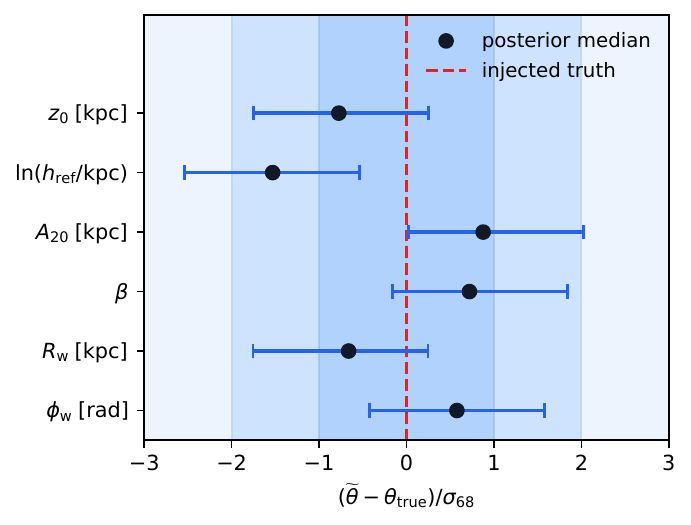}
\caption{\textbf{Parameter recovery in the Asimov test.} Median offsets from injection and central 68\% credible intervals are shown in units of each parameter's interval half-width $\sigsixty$. All six inputs lie within their marginal 95\% intervals, with a maximum median offset of $1.53\sigsixty$. The Asimov fit centres the position likelihoods on the true positions and retains their covariances.}
\label{ed:asimov-parameters}
\end{figure}
\begin{figure}[H]
\renewcommand{\supportfigurewidth}{0.88\linewidth}
\centering
\figureasset{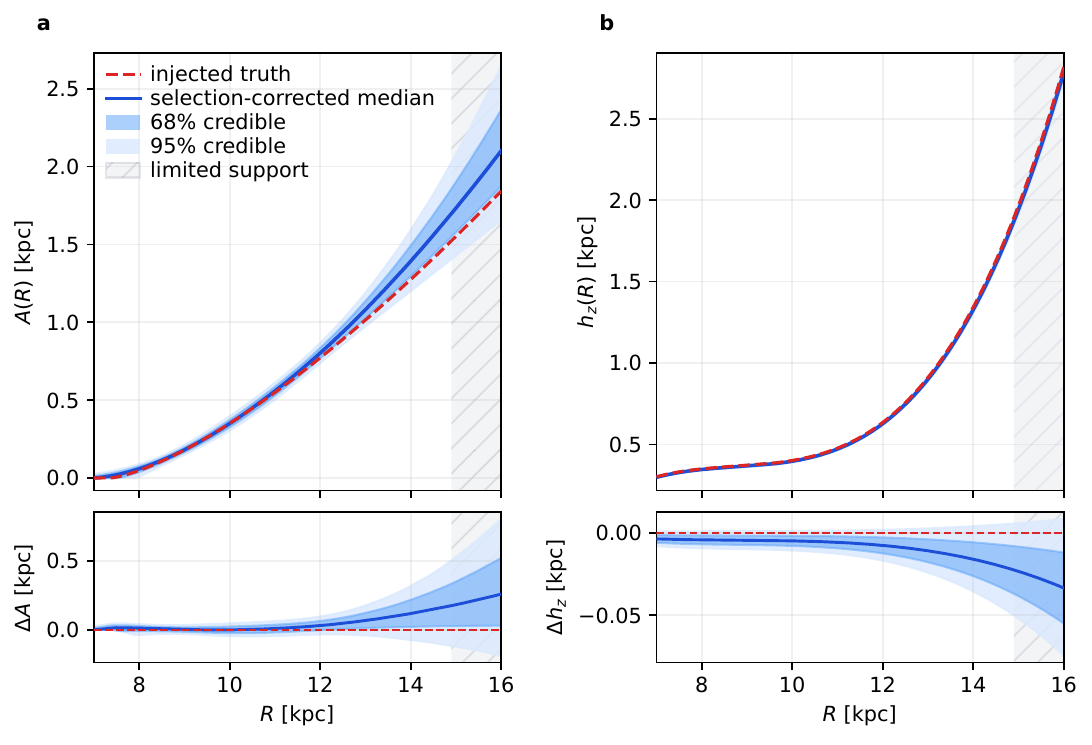}
\caption{\textbf{Recovery of the prescribed warp and flare in the Asimov test.} Weighted posterior medians and pointwise credible bands are compared with the injected amplitude and vertical scale. Residuals are posterior-minus-input differences in kpc. The fit uses true measurement centres and retains the coordinate covariances, selection normalization and numerical settings. Hatching marks $R\geq14.9\kpc$.}
\label{ed:asimov-curves}
\end{figure}

\clearpage

\begin{figure}[H]
\renewcommand{\supportfigurewidth}{0.99\linewidth}
\centering
\figureasset{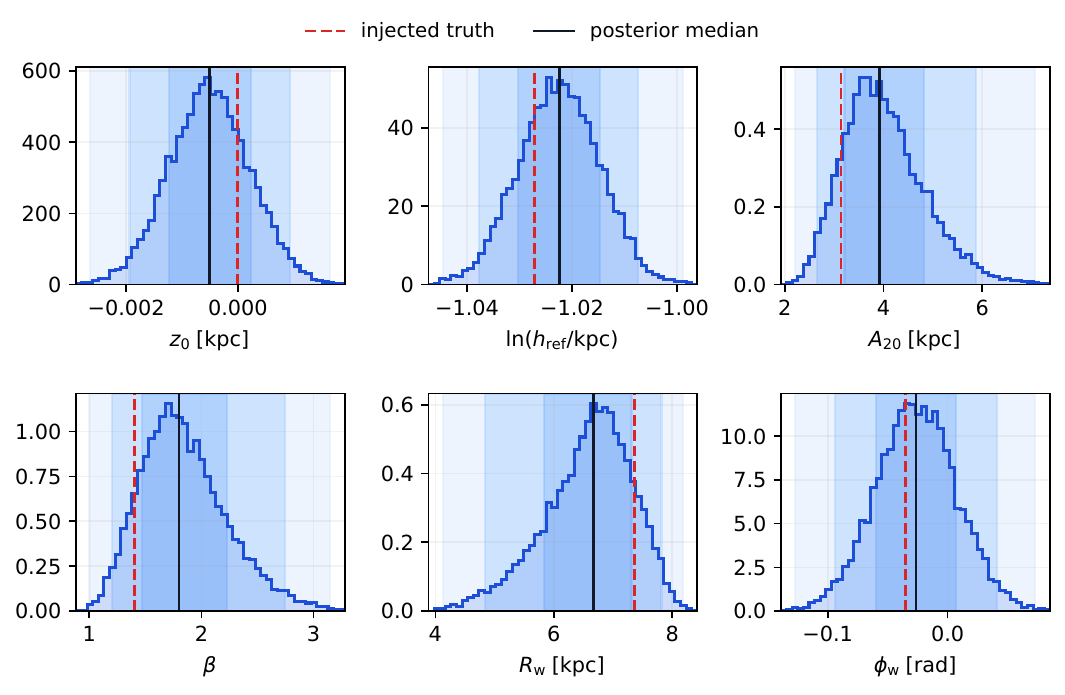}
\caption{\textbf{Parameter constraints in the noisy controlled test.} Histograms show weighted marginal posterior densities for six M3 parameters from one realization of measurement errors. Shading marks the central 68\%, 95\% and 99.7\% intervals from darkest to lightest. Red dashed lines mark the injections, three within 68\% intervals and all six within 95\%. The maximum median offset is $1.05\sigsixty$ (Supplementary Table~\ref{tab:noisy}).}
\label{ed:noisy-marginals}
\end{figure}
\begin{figure}[H]
\renewcommand{\supportfigurewidth}{0.99\linewidth}
\centering
\figureasset{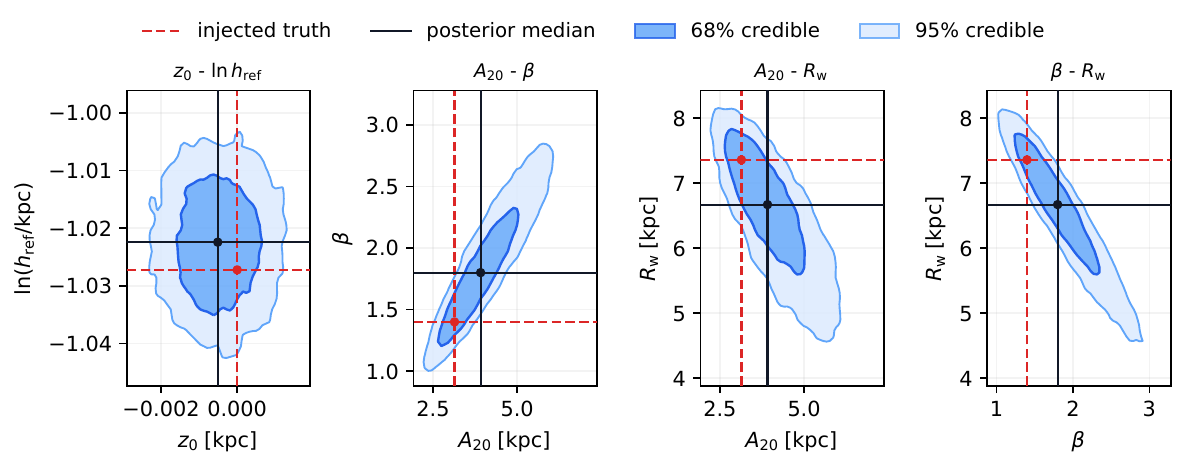}
\caption{\textbf{Correlations between the controlled warp parameters.} Weighted joint posterior regions show how amplitude, radial growth and warp onset vary together. Lines and markers indicate injected values and posterior medians. The amplitude bands in Fig.~\ref{fig:noisy} follow from these joint constraints.}
\label{ed:noisy-joint}
\end{figure}

\clearpage

\begin{figure}[H]
\renewcommand{\supportfigurewidth}{0.99\linewidth}
\centering
\figureasset{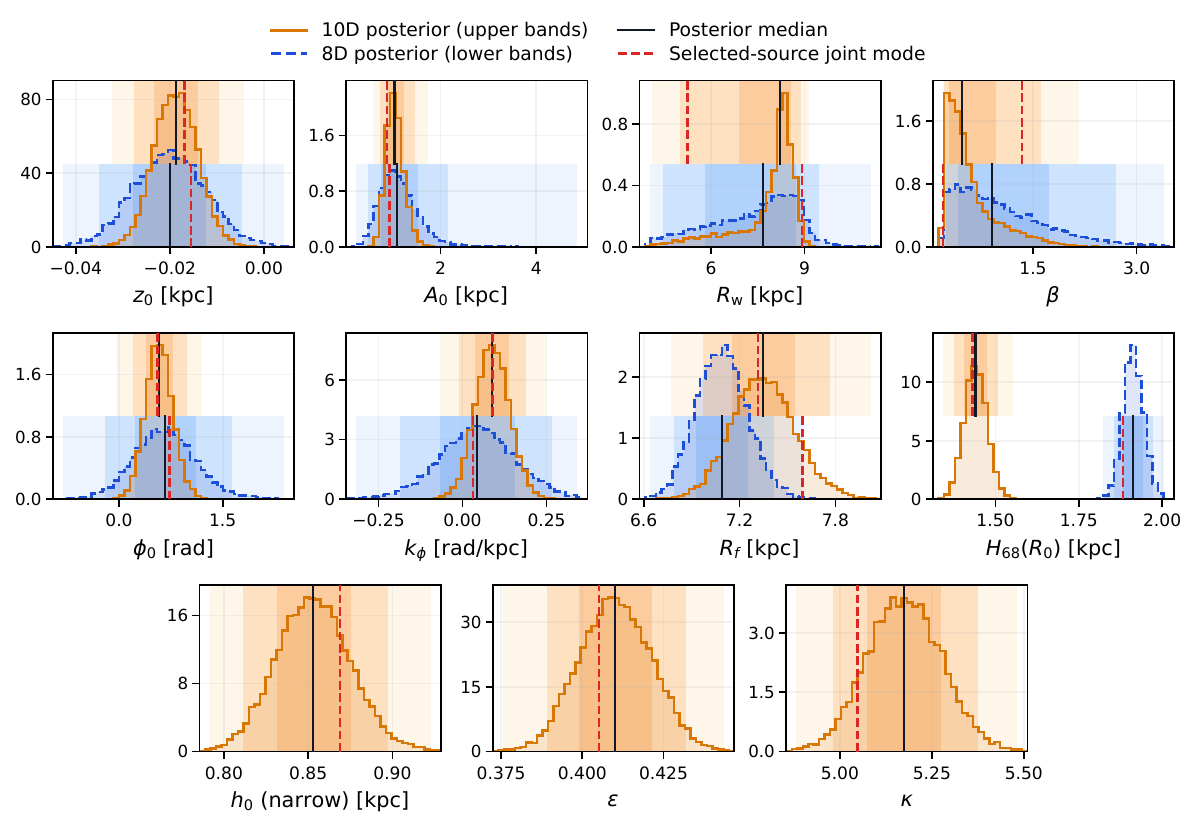}
\caption{\textbf{Single- and two-component fits to the native DWD population.} Blue dashed (8D) and orange solid (10D) histograms show marginal GW posteriors, with common bin edges in shared panels. Shading gives the central 68\%, 95\% and 99.73\% intervals in order of decreasing opacity. Black lines mark posterior medians. Red dashed lines mark the quantities evaluated at each model's joint likelihood maximum for the same selected binaries at their true positions, with selection correction. In shared panels the shading and reference lines occupy the upper half for 10D and the lower half for 8D. The first two rows show seven shared parameters and $H_{68}(R_0)$. The last row shows the 10D narrow scale $h_0$, broad weight $\epsilon$ and scale ratio $\kappa$.}
\label{ed:native-marginals}
\end{figure}
\begin{figure}[H]
\renewcommand{\supportfigurewidth}{0.99\linewidth}
\centering
\figureasset{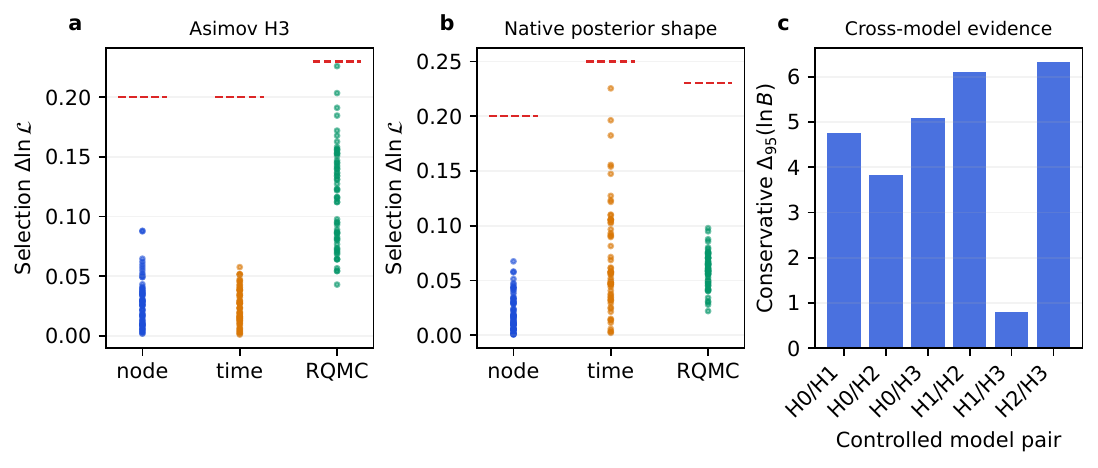}
\caption{\textbf{Numerical checks of the selection correction.} \textbf{a,b}, Asimov H3 pointwise errors and native 10D posterior-shape errors after subtracting the posterior-weighted mean shift, respectively. Node, time and RQMC vary the selection-node count, response-time grid and randomized quasi-Monte Carlo integration. Red dashed tolerances are $(0.20,0.20,0.23)$ in \textbf{a} and $(0.20,0.25,0.23)$ in \textbf{b}, in node/time/RQMC order. \textbf{c}, Conservative evidence allowances $\Delta_{95}(\ln B)$ for the labeled controlled-model pairs. The allowances sum the randomized-integration, pilot-support, node-count, time-grid and support-quadrature terms defined in Methods.}
\label{ed:numerics}
\end{figure}

\clearpage
\section*{Supplementary Information}
\textbf{Contents.} Supplementary Tables~\ref{tab:noisy}--\ref{tab:production} and Supplementary Figs.~\ref{supp:precision}--\ref{supp:native-profiles}.
\setcounter{table}{0}
\renewcommand{\theHtable}{supp.\arabic{table}}
\captionsetup[table]{name=Supplementary Table}

\begin{table}[H]
\centering
\caption{\textbf{Recovery of the controlled parameters with measurement noise.} Offsets are measured in units of each parameter's central 68\% half-width $\sigsixty$. The final column gives the narrower of the reported central intervals containing the injected value. Values are calculated from the saved weighted posterior samples.}
\label{tab:noisy}
\small
\begin{tabular}{lrrrr}
\toprule
Parameter & Injected & Median & Shift / $\sigma_{68}$ & Truth interval\\
\midrule
$z_0$ [kpc] & 0.0000 & $-$0.0005 & $-$0.70 & 68\%\\
$\ln(h_{\rm ref}/{\rm kpc})$ & $-$1.0272 & $-$1.0224 & +0.62 & 68\%\\
$A_{20}$ [kpc] & 3.1390 & 3.9142 & +0.96 & 95\%\\
$\beta$ & 1.4000 & 1.8004 & +1.05 & 95\%\\
$R_{\rm w}$ [kpc] & 7.3580 & 6.6698 & $-$0.94 & 95\%\\
$\phi_{\rm w}$ [rad] & $-$0.0354 & $-$0.0263 & +0.27 & 68\%\\
\bottomrule
\end{tabular}
\end{table}
\begin{table}[H]
\centering
\caption{\textbf{Evidence for warp and flare in the controlled DWD catalogue.} Log Bayes factors are relative to H3. The numerical allowance $\Delta_{95}$ is defined in Methods. Each reported ranking satisfies $|\widehat{\ln B}|-\Delta_{95}>5$. H0 is flat with constant thickness, H1 is flat with flare, and H2 is warped with constant thickness.}
\label{tab:evidence}
\small
\begin{tabular}{lrrr}
\toprule
Model & $\widehat{\ln B}_{H_i,{\rm H3}}$ & Full $\Delta_{95}$ & $|\widehat{\ln B}|-\Delta_{95}$\\
\midrule
H1 & $-$303.3 & 0.8 & 302.5\\
H2 & $-$5454.8 & 6.3 & 5448.5\\
H0 & $-$7748.9 & 5.1 & 7743.8\\
\bottomrule
\end{tabular}
\end{table}
\begin{table}[H]
\centering
\caption{Numerical settings used for the structural inference.}
\label{tab:production}
\small
\begin{tabular}{ll}
\toprule
Component & Setting\\
\midrule
Coordinate integration & Eight scrambles of 128 nodes per event (1,024 total).\\
Selection integration & 3,072 nodes per parent in 24 independent digital shifts.\\
Detector response & 4,096 time samples.\\
Nested calculation & Initial live points: 800; stopping setting: $\Delta\ln Z=0.2$.\\
Latent domain & $0\leq R<16\kpc$ for data, parents and normalization.\\
Primary reporting & $R<14.9\kpc$; outer continuation marked separately.\\
\bottomrule
\end{tabular}
\end{table}

\clearpage

\setcounter{figure}{0}
\renewcommand{\theHfigure}{supp.\arabic{figure}}
\captionsetup[figure]{name=Supplementary Fig.}

\begin{figure}[H]
\renewcommand{\supportfigurewidth}{0.99\linewidth}
\centering
\figureasset{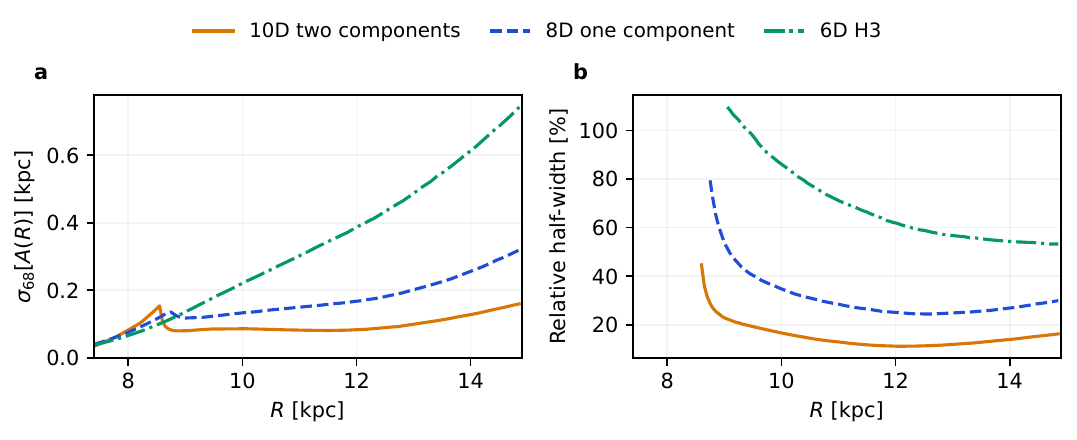}
\caption{\textbf{Posterior precision of the warp amplitude in the native DWD catalogue.} Blue, orange and green show the 8D single-component fit, the 10D two-component fit and the 6D refit with the H3 profile, shown at $R<14.9\kpc$. The absolute half-width is $\sigma_{68}[A(R)]=(Q_{84}-Q_{16})/2$. The relative half-width divides by the posterior median and is shown for $Q_{16}>0$. At $12\kpc$, it is 11.2\%, 25.0\% and 62\% for 10D, 8D and 6D, respectively.}
\label{supp:precision}
\end{figure}
\begin{figure}[H]
\renewcommand{\supportfigurewidth}{0.99\linewidth}
\centering
\figureasset{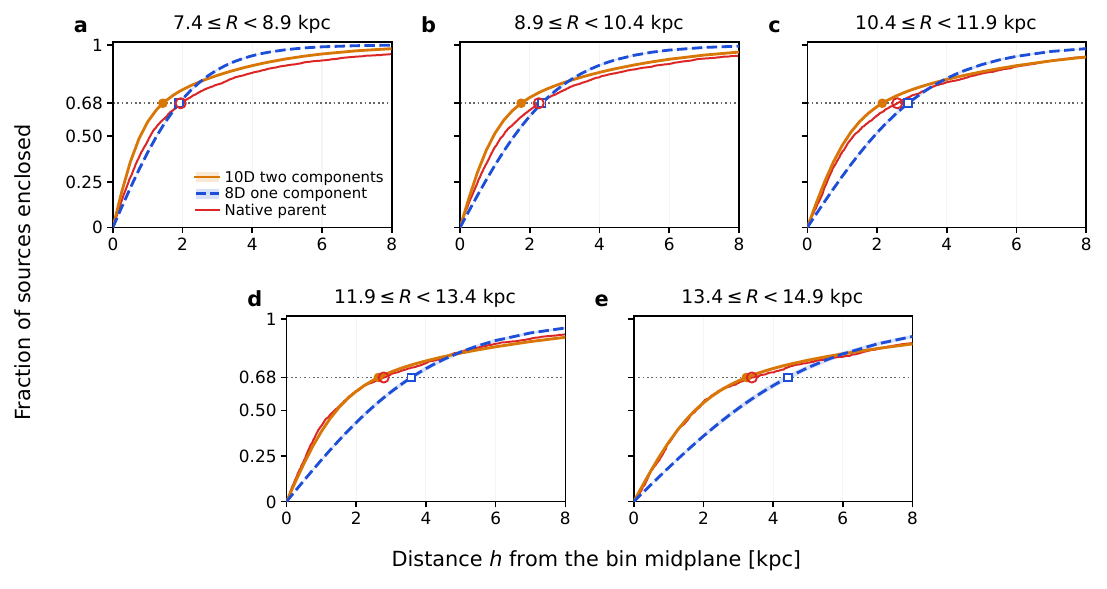}
\caption{\textbf{Vertical structure of the native parent DWD population.} Panels \textbf{a}--\textbf{e} show the fraction of sources within distance $h$ of each profile's fitted bin midplane. Red steps give the empirical fraction among all parent sources in each bin. At the same parent $(R,\phi)$ positions, orange solid and blue dashed curves give the 10D and 8D posterior medians, with pointwise 68\% credible bands. Symbols at an enclosed fraction of 0.68 mark the $H_{68}$ values compared in Fig.~\ref{fig:native}c. In \textbf{d}, 60.5\% of parent sources lie within $2\kpc$, compared with 60.4\% for 10D and 43.3\% for 8D. Sources beyond the $8\kpc$ display limit contribute to the normalization.}
\label{supp:native-profiles}
\end{figure}

\end{document}